\documentclass[10pt,leqno]{amsart}
\usepackage{graphicx}
\usepackage{indentfirst,csquotes}

\usepackage{amssymb,amsthm,amsmath}
\usepackage{xcolor,paralist,hyperref,fancyhdr,etoolbox,tikz-cd}
\newtheorem{th.}{Theorem}[]
\newtheorem{de.}[th.]{Definition}
\newtheorem{ex.}[th.]{Example}
\newtheorem{le.}[th.]{Lemma}
\newtheorem{re.}[th.]{Remark}
\newtheorem{pr.}[th.]{Proposition}
\newtheorem{co.}[th.]{Corollary}
\newtheorem{conj.}[th.]{Conjecture}

\hypersetup{ colorlinks=true, linkcolor=black, filecolor=black, urlcolor=black }

\usepackage{lipsum}

\begin{document}
\title{Local geometric structures in Leibniz gauge theories} 
\author{Ryo Hayami}
\date{\today}
\address{Nagano University}
\email{ryo-hayami@nagano.ac.jp}

\let\thefootnote\relax
\footnotemark 

\begin{abstract}
In this paper, we introduce a generalization of local gauge-theoretic structures associated to Leibniz gauge theories, in which the gauge field takes a value in a Leibniz algebra. We use the datum of an embedding tensor and its local integrated object in the theory of Lie group-rack triples to formulate the local geometric structures in Leibniz gauge theories. We formulate a Leibniz version of a local Maurer-Cartan form and a Maurer-Cartan equation and construct a local gauge transformation determined by a local Lie rack valued function. Moreover, we construct the Leibniz analog of a local parallel transport as a prefunctor between two local Lie rackoids. 
\end{abstract}
\maketitle

\tableofcontents

\bigskip

\section{Introduction}

A gauge theory can be described in terms of a connection on a principal bundle. Using this notion, we can define a parallel transport, which is a map from the path in the spacetime manifold $M$ to the structure group $G$. In the case of a trivial bundle, a connection can be described by a 1-form on $M$ taking values in the tangent Lie algebra $\mathfrak{g}$ of $G$. Let $P(M)$ be the space of morphisms in the path groupoid over $M$. The assignment given by the path-ordered exponential
\begin{equation}
P(M)\ni\gamma\mapsto P\exp\int_{\gamma}A\in G
\end{equation}
defines the parallel transport functor from the path groupoid on $M$ to the structure group $G$, regarded as a one-object groupoid. There is a one-to-one correspondence between these smooth functors and $\mathfrak{g}$-valued one forms on $M$. Moreover, we can consider the category of $\mathfrak{g}$-valued one forms on $M$ whose morphism between two $\mathfrak{g}$-valued one forms is given by the gauge transformation of these forms. Explicitly, for $A,A'\in\Omega^{1}(M,\mathfrak{g})$, the morphism $h:A\to A'$ is given by a smooth function $h:M\to G$ such that
\begin{equation}
A'=Ad_{h^{-1}}(A)+h^{*}\theta
\end{equation}
where $\theta$ is the Maurer-Cartan form on $G$.

In modern physics, we naturally encounter higher-dimensional connection-like objects. Such theories, which are called higher gauge theories, become central objects in the study of higher geometry in mathematical physics.

An important class of higher gauge theories is a Leibniz gauge theory\cite{Bonezzi:2019ygf}, whose one form gauge field takes a value in a Leibniz algebra. A (left) Leibniz algebra is a vector space with a bilinear bracket $[-,-]$ which satisfies 
\begin{equation}
[u,[v,w]]=[[u,v],w]+[v,[u,w]]
\end{equation}
for all $u,v,w\in V$. This can be seen as a non-antisymmetric generalization of a Lie algebra. When we use the technique of the Yang-Mills construction for Leibniz gauge theories, additional gauge fields of higher form degree are required because Leibniz bracket is not antisymmetric. This leads to a mechanism which is called a tensor hierarchy\cite{deWit:2005hv,deWit:2008gc}.

An important property of a Leibniz algebra is that any Leibniz algebra can be endowed with the structure which is called an augmented Leibniz algebra. Moreover, in some physical models such as gauged supergravities, we encounter mechanisms including Leibniz algebras which is called embedding tensors\cite{kotov2020embedding}. In such theories, we obtain a "relaxed" structure of augmented Leibniz algebras. Therefore, it is reasonable to think that, for a Leibniz gauge theory, its one form gauge field is described in terms of an augmented Leibniz algebra, or a relaxed augmented Leibniz algebra, instead of an ordinary Leibniz algebra.

An embedding tensor is defined as follows. Let $\mathfrak{g}$ be a Lie algebra and $V$ be a representation space of $\mathfrak{g}$. An embedding tensor is a map $\theta:V\to\mathfrak{g}$ satisfying some compatibility conditions. Due to the conditions $V$ becomes a Leibniz algebra. In the context of Leibniz gauge theories, an embedding tensor describes how the gauge algebra is embedded into the global symmetry algebra. In this setting, $\mathfrak{g}$ corresponds to the global symmetry algebra and $\mathrm{Im}(\theta)\subset \mathfrak{g}$ corresponds to the gauge algebra of the theory. The triple $(\mathfrak{g},V,\theta)$ is called a Lie-Leibniz triple\cite{Lavau:2017tvi}.

Leibniz gauge theories are described by Leibniz algebra valued one forms and their infinitesimal gauge transformations are given in articles in physics. Nevertheless, the local (finite) or global gauge-theoretic structures, such as gauge transformations and parallel transports, have hardly been discussed yet. Understanding these structures is an important task in the geometry of Leibniz gauge theories.  

The aim of this paper is to study the local geometric structure underlying Leibniz gauge theories. In particular, we want to find a generalization of the theory of gauge transformations and parallel transports which associates to Leibniz gauge theories at the local level. 

To construct such a theory, we need to define a "structure group" for a Leibniz algebra. We use the theory of Lie racks for this process.

A Lie rack was introduced in \cite{kinyon2007leibniz} as an integrated object of a Leibniz algebra.

The definition of a Lie rack is as follows. 

\begin{de.}

A set $X$ with a binary operation $\triangleright:X\times X \rightarrow X$ is a rack if it satisfies 
\begin{equation}
x\triangleright(y\triangleright z)=(x\triangleright y)\triangleright(x\triangleright z)
\end{equation}
for all $x,y,z\in X$ and the map $x\triangleright-:X\rightarrow X$ is bijective. A rack $(X,\triangleright)$ with a distinguished point $e\in X$ is a pointed rack if $e\triangleright x=x, x\triangleright e=e$ for all $x\in X$. When $X$ is a smooth manifold and $\triangleright$ is smooth, $(X,\triangleright,e)$ is a Lie rack.

\end{de.}

For a (Lie) group $G$, $(G,\triangleright,e_{G})$ is a (Lie) rack where $g_{1}\triangleright g_{2}=g_{1}g_{2}g_{1}^{-1}$ and $e_{G}$ is the unit element of $G$. This rack is called a conjugation (Lie) rack of $G$.

The tangent space of a Lie rack $X$ at $e$ with the infinitesimal bracket of the operation $\triangleright$ satisfies the conditions of a Leibniz algebra. Therefore, Lie racks can be seen as integrated objects of Leibniz algebras.

Lie's third theorem states that, for every Lie algebra $\mathfrak{g}$, we can integrate into a Lie group whose tangent structure at the unit $e_{G}$ is $\mathfrak{g}$. In \cite{bordemann2017global}, an integration procedure for a given Leibniz algebra into a Lie rack was introduced. The main point of this procedure is that, instead a direct integration of a Leibniz algebra, an augmented Leibniz algebra is integrated into an augmented Lie rack.

As a generalization of this method, in \cite{hayami2025integration} the author introduced a Lie group-rack triple, an integrated object of a Lie-Leibniz triple. Moreover, the author introduced a local integration procedure for a given Lie-Leibniz triple as a generalization of the integration procedure in \cite{bordemann2017global}. In this paper, the local geometric structures in Leibniz gauge theories are constructed using this locally integrated object.

After some preparation about Leibniz algebras and Lie racks, first we construct the local Maurer-Cartan form for a given Lie-Leibniz triple. Next, we derive a local gauge transformation between two Leibniz algebra valued one forms. Finally, we construct a local parallel transport defined by the Leibniz-algebra valued one forms as a prefunctor between two local Lie rackoids. A local Lie rackoid is a Lie rack analog of a local Lie groupoid and this construction generalizes the construction of a usual parallel transport functor. 

\section{Lie-Leibniz triples and Lie group-rack triples}

First, we prepare the structures needed for the construction of the local geometric structure in Leibniz gauge theories.

First, we recall an augmented Leibniz algebra.

\begin{de.}

Let $\mathfrak{g}$ be a Lie algebra and act on a vector space $V$. We say that $V$ together with a linear map $\theta:V\rightarrow \mathfrak{g}$ is an augmented Leibniz algebra when it satisfies
\begin{equation}
\theta(g\cdot v)=[g,\theta(v)]_{\mathfrak{g}}
\end{equation}
for all $g\in \mathfrak{g}$ and all $v\in V$. 

\end{de.}

Let $V$ be an augmented Leibniz algebra with $\theta:V\rightarrow \mathfrak{g}$. Then $V$ has a Leibniz bracket given by
\begin{equation}
[u,v]:=\theta(u)\cdot v.
\end{equation}

Conversely, we can construct the structure of the augmented Leibniz algebra for every Leibniz algebra as follows. 

We take the subspace of $V$ spanned by the Leibniz bracket of the same element $v\in V$. We write this subspace as
\begin{equation}
Sq(V):=span\{[v,v]|v\in V\}.
\end{equation}

For any Leibniz algebra $V$, the quotient $\overline{V}:=V/Sq(V)$ becomes a Lie algebra, $V$ becomes a $\overline{V}$-module induced by the Leibniz bracket, and $(\overline{V},V,\pi)$ becomes an augmented Leibniz algebra where $\pi:V\rightarrow \overline{V}$ is the quotient map. Thus we can obtain the associated augmented Leibniz algebra for every Leibniz algebra.

For an augmented Leibniz algebra, the global integrated object was given in \cite{bordemann2017global}, using the notion of an augmented Lie rack. An augmented Lie rack is a Lie-version of an augmented rack which was introduced in \cite{fenn1992racks}.

\begin{de.}

Let $G$ be a Lie group and act on a manifold $X$ with a point $e\in X$ such that $g\cdot e=e$ for all $g\in G$. We say that $X$ with a smooth map $\Theta:X\rightarrow G$ is an augmented Lie rack if
\begin{equation}
\Theta(e)=e_{G}    
\end{equation}
and
\begin{equation}\label{ar}
\Theta(g\cdot x)=g\Theta(x)g^{-1}
\end{equation}
holds for all $g\in G$ and all $x\in X$. 

\end{de.}

Let $X$ be an augmented Lie rack with $\Theta:X\rightarrow G$ and $e\in X$. Then $X$ has a rack product given by
\begin{equation}
x\triangleright y:=\Theta(x)\cdot y.
\end{equation}
for all $x,y\in X$.

In some physical models such as gauged supergravities, we encounter a generalization of augmented Leibniz algebras, which is formalized as Lie-Leibniz triples\cite{Lavau:2017tvi}. The definition of a Lie-Leibniz triple is as follows.

\begin{de.}

A Lie-Leibniz triple is a triple $(\mathfrak{g},V,\theta)$ where $(\mathfrak{g},[-,-]_{\mathfrak{g}})$ is a Lie algebra, $(V,[-,-])$ is a Leibniz algebra which is also a $\mathfrak{g}$-module and $\theta:V\rightarrow\mathfrak{g}$ is a linear map called the embedding tensor.

These structures satisfy the following two conditions for all $u,v\in V$.

\begin{description}

\item[linear constraint]$[u,v]=\theta(u)\cdot v$. 

\item[quadratic constraint] $\theta[u,v]=[\theta(u),\theta(v)]_{\mathfrak{g}}$.

\end{description}

\end{de.}

Note that, due to the quadratic constraint, we can derive the similar constraint for the combinatorics of the Leibniz bracket as follows.
\begin{equation}
\theta[u,[v,w]]=[\theta(u),\theta[v,w]]_{\mathfrak{g}}=[\theta(u),[\theta(v),\theta(w)]_{\mathfrak{g}}]_{\mathfrak{g}}
\end{equation}
\begin{equation}
\theta[[u,v],w]=[\theta[u,v],\theta(w)]_{\mathfrak{g}}=[[\theta(u),\theta(v)]_{\mathfrak{g}},\theta(w)]_{\mathfrak{g}}
\end{equation}
and so on.

We remark about the antisymmetrized bracket and symmetrized bracket. For a Leibniz algebra $(V,[-,-])$, we define the antisymmetrized and symmetrized bracket via
\begin{equation}
[u,v]_{-}:=\frac{1}{2}([u,v]-[v,u]),
\end{equation}
\begin{equation}
[v_{1},v_{2}]_{+}:=\frac{1}{2}([v_{1},v_{2}]+[v_{2},v_{1}]).
\end{equation}

From the quadratic constraint, we can derive the images of these brackets under the embedding tensor as follows:
\begin{equation}
\theta[u,v]_{-}=\theta\left(\frac12([u,v]-[v,u])\right)=\frac{1}{2}([\theta(u),\theta(v)]_{\mathfrak{g}}-[\theta(v),\theta(u)]_{\mathfrak{g}})=[\theta(u),\theta(v)]_{\mathfrak{g}}=\theta[u,v]
\end{equation}
\begin{equation}
\theta[u,v]_{+}=\theta\left(\frac12([u,v]+[v,u])\right)=\frac{1}{2}([\theta(u),\theta(v)]_{\mathfrak{g}}+[\theta(v),\theta(u)]_{\mathfrak{g}})=0.
\end{equation}
We can derive the similar constraint for the combinatorics of the these brackets.

For every augmented Leibniz algebra $\theta:V\to\mathfrak{g}$, $(\mathfrak{g},V,\theta)$ becomes a Lie-Leibniz triple. A Lie-Leibniz triple is called strict if the triple satisfies the conditions of an augmented Leibniz algebra. To associate with every Lie-Leibniz triple, we have to "relax" the conditions of an augmented Leibniz algebra. 

\begin{de.}

Let $\mathfrak{g}$ be a Lie algebra and act on a vector space $V$. We say that $V$ together with a linear mapping $\theta:V\rightarrow \mathfrak{g}$ and a Lie subalgebra $\mathfrak{g}'\subset\mathfrak{g}$ including $\mathrm{Im}(\theta)$ is a relaxed augmented Leibniz algebra when it satisfies
\begin{equation}
\theta(g\cdot v)=[g,\theta(v)]_{\mathfrak{g}}
\end{equation}
for all $g\in \mathfrak{g}'$ and all $v\in V$. 

\end{de.}

For every Lie-Leibniz triple $(\mathfrak{g},V,\theta)$, $\mathrm{Im}(\theta)$ is a Lie subalgebra (but not necessarily a Lie ideal) of $\mathfrak{g}$ and $(\mathfrak{g},V,\theta,\mathrm{Im}(\theta))$ is a relaxed augmented Leibniz algebra.

As the global object associated with a Lie-Leibniz triple, we introduce a Lie group-rack triple.

\begin{de.}

A group-rack triple is a triple $(G,X,\Theta)$ where $G$ is a group with a unit element $e_{G}$, $(X,\triangleright,e)$ is a pointed rack where $X$ is a $G$-set and $\Theta:X\rightarrow G$ is a map that maps $e\in X$ to a unit element $e_{G}$ and that satisfies the following two conditions for all $x,y\in X$. 

\begin{description}

\item[linear constraint] $x\triangleright y=\Theta(x)\cdot y$. 

\item[quadratic constraint] $\Theta(x\triangleright y)=\Theta(x)\Theta(y)\Theta^{-1}(x)$.

\end{description}

A Lie group-rack triple is a group-rack triple $(G,X,\Theta)$ where $G$ is a Lie group, $(X,\triangleright,e)$ is a Lie rack on which $G$ acts smoothly and $\Theta:X\rightarrow G$ is a smooth mapping. 

\end{de.}

Like a relaxed augmented Leibniz algebra, we also have to "relax" the conditions of an augmented Lie rack to associate with a Lie group-rack triple.

\begin{de.}
Let $G$ be a Lie group and act on a manifold $X$ with a distiguished point $e\in X$. We say that $X$ with a smooth map $\Theta:X\rightarrow G$ and a Lie subgroup $G'\subset G$ including $\mathrm{Im}(\Theta)$ is a relaxed augmented Lie rack if
\begin{equation}
\Theta(e)=e_{G}    
\end{equation}
and
\begin{equation}
\Theta(g\cdot x)=g\Theta(x)g^{-1}
\end{equation}
holds for all $g\in G'$ and all $x\in X$. 

\end{de.}

Let $(X,G,\Theta:X\rightarrow G,G')$ be a relaxed augmented Lie rack. Then $X$ has a rack product given by
\begin{equation}
x\triangleright y:=\Theta(x)\cdot y.
\end{equation}

The general tangent structure of a relaxed augmented Lie rack is a relaxed augmented Leibniz algebra.

The relation between relaxed augmented Leibniz algebras and relaxed augmented Lie racks is summarized as follows.

\begin{pr.}
Let $(G,(X,e),\Theta:X\rightarrow G,G')$ be a relaxed augmented Lie rack, $\mathfrak{g},\mathfrak{g'}$ be the Lie algebra of $G,G'$, and $V:=T_{e}X$. We give $V$ a structure of $\mathfrak{g}$-module via the differential at $e\in X$ of the Lie group action of $G$ on $X$. Explicitly, we define
\begin{equation}
a\cdot v=\left.\frac{d}{d t}T_{e}L_{a(t)}(v)\right|_{t=0}
\end{equation}
for all $a\in\mathfrak{g}$ and $v\in V$, where $t\mapsto a(t)\in G$ is any smooth curve on $t\in[-1,1]$ satisfying $a(0)=e_{G}$ and $da/dt(0)=a\in\mathfrak{g}$ and $L_{a(t)}$ is the Lie group action of $G$ on $X$. Let $\theta=d\Theta:V\rightarrow\mathfrak{g}$ be a differential of $\Theta$ at $e\in X$. Then $(\mathfrak{g},V,\theta,\mathfrak{g'})$ is a relaxed augmented Leibniz algebra. We call this 4-tuple the tangent relaxed augmented Leibniz algebra of $(G,(X,e),\Theta:X\rightarrow G,G')$.

Moreover, let $(G_{i},X_{i},\Theta_{i})(i=1,2)$ be the underlying Lie group-rack triples of a relaxed augmented Lie rack $(G_{i},(X_{i},e_{i}),\Theta_{i}:X_{i}\rightarrow G_{i},G'_{i})$ and $(\Phi,\Psi):(G_{1},X_{1},\Theta_{1})\rightarrow(G_{2},X_{2},\Theta_{2})$ a morphism of Lie group-rack triples. Then, $(\varphi=T_{e_{G_{1}}}\Phi,\psi=T_{e_{X_{1}}}\Psi):(\mathfrak{g}_{1},V_{1},\theta_{1})\rightarrow(\mathfrak{g}_{2},V_{2},\theta_{2})$ is a morphism of Lie-Leibniz triples where $(\mathfrak{g}_{i},V_{i},\theta_{i},\mathfrak{g}'_{i})$ are the tangent relaxed augmented Leibniz algebra of $(G_{i},(X_{i},e_{i}),\Theta_{i}:X_{i}\rightarrow G_{i},G'_{i})$.

\end{pr.}

Thus we can see that a Lie group-rack triple is to a Lie-Leibniz triple what a Lie group is to a Lie algebra.

Next, we introduce a local relaxed augmented Lie rack, which for a Lie-Leibniz triple is a local Lie group for a Lie algebra.

\begin{de.}
A local rack is a set $X$ with a subset $\Omega\subset X\times X$ and a binary operation $\triangleright:\Omega\rightarrow X$ which satisfies the following conditions.

\begin{enumerate}
    \item $x\triangleright(y\triangleright z)=(x\triangleright y)\triangleright (x\triangleright z)$ holds for all $x,y,z\in X$ such that the binary operations exist.

    \item If $x\triangleright y=x\triangleright z$, then $y=z$.
\end{enumerate}

We say that a local rack is pointed if there exists $e\in X$ such that $e\triangleright x=x$ and $x\triangleright e=e$ for all $x\in X$. A local Lie rack is a pointed local rack $(X,\Omega,e)$ where $X$ is a smooth manifold, $\Omega$ is an open subset of $X\times X$ and $\triangleright:\Omega\rightarrow X$ is smooth.
\end{de.}

The local version of a Lie group action on a manifold is defined as follows. 

\begin{de.}
Let $G$ be a group with a unit element $e_{G}$. A local $G$-set is a set $X$ with a subset $\Omega\subset G\times X$ and a map $q:\Omega\rightarrow X$ which satisfies the following conditions.

\begin{enumerate}

\item If $(h,x),(gh,x),(g,q(h,x))\in\Omega$, then $q(g,q(h,x))=q(gh,x)$.

\item $(e_{G},x)\in\Omega$ and $q(e_{G},x)=x$ for all $x\in X$.

\end{enumerate}

Assume that $G$ is a Lie group. A local smooth $G$-set is a smooth manifold $X$ with a local $G$-set structure where $\Omega$ is an open subset of $G\times X$ and $q:\Omega\rightarrow X$ is smooth. A fixed point of a local smooth $G$-set is $e_{X}\in X$ such that $(g,e_{X})\in\Omega$ and $q(g,e_{X})=e_{X}$ for all $g\in G$.
\end{de.}

With the above definition, we can define a local relaxed augmented Lie rack.

\begin{de.}

Let $G$ be a Lie group, and $X$ be a local smooth $G$-set with a map $q:\Omega\rightarrow X$, which has a fixed point $e_{X}\in X$. We say that $X$ together with a smooth map $\Theta:X\rightarrow G$ and a Lie subgroup $G'\subset G$ including $\mathrm{Im}(\Theta)$ is a local relaxed augmented Lie rack when it satisfies
\begin{equation}
\Theta(e_{X})=e_{G}
\end{equation}
and
\begin{equation}
\Theta(q(g,x))=g\Theta(x)g^{-1}
\end{equation}
for all $(g,x)\in G'\times X\cap\Omega$. 
    
\end{de.}

For a local relaxed augmented Lie rack $(G,(X,e_{X}),q:\Omega\rightarrow X,,\Theta,G')$, $(X,\Omega',e_{X})$ becomes a local Lie rack with
\begin{equation}
x\triangleright y:=q(\Theta(x),y)
\end{equation}
for all $(x,y)\in\Omega'$ where
\begin{equation}
\Omega':=\{(x,y)\in X\times X|(\Theta(x),y)\in\Omega\}.
\end{equation}

Let $\mathfrak{g}$ and $\mathfrak{g}'$ be the tangent Lie algebra of $G$ and $G'$, $V:=T_{e_{X}}X$ be the tangent space of $X$, and $dq:\mathfrak{g}\times V\rightarrow V$ and $\theta=d\Theta:V\rightarrow\mathfrak{g}$ be the differential of $q$ and $p$. Then $(\mathfrak{g},V,\theta,\mathfrak{g}')$ becomes a relaxed augmented Leibniz algebra and $(\mathfrak{g},V,\theta)$ becomes a Lie-Leibniz triple. We call this triple the tangent Lie-Leibniz triple of $(G,(X,e_{X}),q:\Omega\rightarrow X,\Theta,G')$.

For every real finite-dimensional Lie-Leibniz triple $(\mathfrak{g},V,\theta)$, we can construct a local relaxed augmented Lie rack whose tangent Lie-Leibniz triple is $(\mathfrak{g},V,\theta)$. In other words, we have the local version of Lie's third theorem for Lie-Leibniz triples. From the next section, we use this integrated object.

\section{Local Maurer-Cartan forms for Lie group-rack triples}

In this section, we formulate a local Maurer-Cartan form for a Lie group-rack triple $(G,X,\Theta)$. For the discussions from this section, we assume that $(G,X,\Theta)$ locally coincides with the local relaxed augmented Lie rack constructed in \cite{hayami2025integration}. We explain the assumption in detail.

Let $(\mathfrak{g},V,\theta)$ be a Lie-Leibniz triple, $G$ be the connected and simply connected Lie group whose tangent Lie algebra is $\mathfrak{g}$ and $G'$ be the connected Lie subgroup of $G$ whose tangent Lie algebra is $\mathrm{Im}(\theta)$. We prepare the manifold $\tilde{X}=\{(v,\exp(\theta(v)))\in V\times G'\}$ where $\exp:\mathfrak{g}\to G$ is the exponential map of Lie algebras. $\tilde{X}$ has a smooth $G$-action induced by the $G$-module structure on $V$. We take a distinguished point $(0,e_{G'})\in V\times G'$ and define a map $\Theta:\tilde{X}\to G'$ as the projection onto $G'$. Then $(G,\tilde{X},\Theta,G')$ is a relaxed augmented Lie rack whose tangent Lie-Leibniz triple is $(\mathfrak{g},V,\theta)$. Our assumption is that there is an open neiborhood $U_{X}\subset X$ at $e\in X$ which is isomorphic as a local Lie rack to an open neiborhood $\tilde{U}\subset \tilde{X}$ at $(0,e_{G}\in \tilde{X}$. Moreover, we assume that $(v,\exp(\theta(v)))\in\tilde{U}$ means $(-v,\exp(-\theta(v)))\in\tilde{U}$ and that $\Theta(\tilde{U})\in G$ is locally diffeomorphic to an open neiborhood in $\mathfrak{g}$ at $0$. Through the identification $U_{X}\simeq\tilde{U}$, we write the point $x\in U_{X}$ near $e$ as $x=(x_{0},\exp(\theta(x_{0})))$ for $x_{0}\in V$. The local $G$-action on $U_{X}$ is expressed as
\begin{equation}
g\cdot(v,\exp(\theta(v)))=(g(v),\exp(\theta(g(v))))
\end{equation}
and, when $g\in G'$, this action coincides with the adjoint action. In other words, the formula 
\begin{equation}
\exp(\theta(g'(v)))=g'\exp(\theta(v)) g'^{-1}
\end{equation} 
is satisfied for all $g'\in G'$ and hence we have $\Theta(g'\cdot\exp(v))=g' \Theta(\exp(v))g'^{-1}$. We call such $U_{X}$ the local rack structure of $(G,X,\Theta)$.

For $x=(x_{0},\exp(\theta(x_{0})))\in \tilde{X}$, we define a diffeomorphism $L_{x^{-1}}:\tilde{X}\to \tilde{X}$ by
\begin{equation}
L_{x^{-1}}(v,\exp(\theta(v))):= (BCH_{[-,-]_{-}}(-x_{0},v),\exp(\theta(-x_{0}))\exp(\theta(v)))
\end{equation}
where $BCH_{[-,-]_{-}}(-x_{0},v)\in V$ is defined by replacing the Lie bracket of the Baker-Campbell-Hausdorff formula for $\log(\exp(-)\exp(-))$ with the antisymmetrized bracket of the Leibniz algebra. Explicitly, 
\begin{equation}
BCH_{[-,-]_{-}}(-x_{0},v):=-x_{0}+v-\frac{1}{2}[x_{0},v]_{-}+\frac{1}{12}([x_{0},[x_{0},v]_{-}]_{-}-[v,[v,x_{0}]_{-}]_{-})+\cdots.
\end{equation}

When $(\mathfrak{g},V,\theta)=(\mathfrak{g},\mathfrak{g},id_{\mathfrak{g}})$, this formula becomes the usual Baker-Campbell-Hausdorff formula for $\log(\exp(-)\exp(-))$. 

For a general Lie-Leibniz triple $(\mathfrak{g},V,\theta)$, the image of $BCH_{[-,-]_{-}}(-x_{0},v)$ under $\theta$ becomes 
\begin{align*}
\theta(BCH_{[-,-]_{-}}(-x_{0},v))&=-\theta(x_{0})+\theta(v)-\frac{1}{2}\theta([x_{0},v]_{-})\\
&+\frac{1}{12}(\theta([x_{0},[x_{0},v]_{-}]_{-})-\theta([v,[v,x_{0}]_{-}]_{-}))+\cdots\\
&=-\theta(x_{0})+\theta(v)-\frac{1}{2}[\theta(x_{0}),\theta(v)]_{\mathfrak{g}}\\
&+\frac{1}{12}([\theta(x_{0}),[\theta(x_{0}),\theta(v)]_{\mathfrak{g}}]_{\mathfrak{g}})-([\theta(v),[\theta(v),\theta(x_{0})]_{\mathfrak{g}}]_{\mathfrak{g}})+\cdots\\
\end{align*}
and this is the usual BCH formula for $\exp(\theta(-x))\exp(\theta(v))$. Therefore, this map is well-defined.

$L_{x^{-1}}$ induces a map of the tangent space $dL_{x^{-1}}|_{x}:T_{x}X\to T_{e}X=V$. Note that we used not the original Leibniz bracket but the antisymmetrized bracket to make the formula $L_{x^{-1}}x=e$ hold. We use this map to define a local Maurer-Cartan form.

\begin{de.}

Let $(G,X,\Theta)$ be a Lie group-rack triple with the local rack structure $U_{X}$. We say that $\omega\in\Omega^{1}(U_{X},V)$ is the local Maurer-Cartan form on $(G,X,\Theta)$ if $\omega(E_{x})=dL_{x^{-1}}E_{x}$ for all $E_{x}\in T_{x}X$.

\end{de.}

We derive some properties of the local Maurer-Cartan form on $(G,X,\Theta)$. 

First, the restriction to $x\in X$
\begin{equation}
\omega_{x}(-):T_{x}X\to V
\end{equation}
is an isomorphism for all $x\in U_{X}$ and $\omega(e):T_{e}X\to V$ is the identity map. When $(\mathfrak{g},V,\theta)=(\mathfrak{g},\mathfrak{g},id)$, it locally coincides with the usual Maurer-Cartan form.

Let $\omega_{G'}$ be the Maurer-Cartan form on $G'$. We denote the pullback of $\omega_{G'}$ along $\Theta:X\to G'$ by $\omega_{\Theta}\in\Omega^{1}(X,\mathfrak{g})$.

The following proposition is important for deriving the Maurer-Cartan equation associated to a Lie-Leibniz triple.

\begin{pr.}

For every $x\in U_{X}$ and $E_{x}\in T_{x}X$, the following formula holds:

\begin{equation}
\theta(\omega_{x}(E_{x}))=\omega_{\Theta,x}(E_{x}).
\end{equation}

\end{pr.}

\begin{proof}

Let $x=(x_{0},\exp(\theta(x_{0})))\in X$. We can check that $\theta\circ\omega$ locally coincides with $\omega_{\Theta}\in\Omega^{1}(X,\mathfrak{g})$ as follows.
\begin{align*}
\theta\circ\omega_{x}(E_{x})&=\theta(dL_{x^{-1}}(E_{x}))\\
&=\left.\frac{d}{dt}\exp(-\theta( x_{0}))\cdot\exp(\theta( x_{0}+tE_{x}))\right|_{t=0}\\
&=\left.\frac{d}{dt}\Theta(x)^{-1}\cdot\Theta((x_{0}+tE_{x},\exp( \theta(x_{0}+tE_{x}))))\right|_{t=0}\\
&=\omega_{G',\Theta(x)}(\theta(E_{x}))=\omega_{\Theta,x}(E_{x}).
\end{align*}

\end{proof}

From this proposition, we derive the Maurer-Cartan equation for a local Maurer-Cartan form on a Lie group-rack triple.

Before that, we recall about a bracket of Leibniz algebra valued forms. For $A=\alpha\otimes f\in V\otimes \Omega^{1}(M)$ and $B=\beta\otimes g\in V\otimes \Omega^{1}(M)$, we define
\begin{equation}
[A,B]:=[\alpha,\beta]\otimes f\wedge g.
\end{equation}

For $A=\sum_{i}\alpha_{i}\otimes f_{i}dx^i\in V\otimes \Omega^{1}(M)$, $[A,A]$ becomes
\begin{align*}
[A,A]&=\sum_{i,j}[\alpha_{i},\alpha_{j}]f_{i}f_{j}dx^{i}\wedge dx^j\\
&=\sum_{i>j}2[\alpha_{i},\alpha_{j}]_{-}f_{i}f_{j}dx^{i}\wedge dx^j.
\end{align*}

Now we derive the Maurer-Cartan equation for a Lie-Leibniz triple. For the local Maurer-Cartan form $\omega$ on a Lie group-rack triple $(G,X,\Theta)$, $\theta\circ\omega\in \Omega(U_{X},\mathfrak{g}')$ is the pullback along $\Theta$ of the Maurer-Cartan form on $G'$. The Maurer-Cartan equation for $\theta\circ\omega$ is as follows.
\begin{align*}    
&d(\theta\circ\omega)+\frac12[\theta\circ\omega,\theta\circ\omega]_{\mathfrak{g}}\\
=&\theta(d\omega+\frac12[\omega,\omega])=0.
\end{align*}
(Here we used the quadratic constraint $\theta[u,v]=[\theta(u),\theta(v)]_{\mathfrak{g}}$.) Therefore, there is a 2-form $\alpha\in \Omega^{2}(U_{X},\mathrm{Ker}(\theta))$ which satisfies 
\begin{equation}\label{mc}
d\omega+[\omega,\omega]=\alpha.
\end{equation}
This formula can be seen as the Maurer-Cartan equation for $(G,X,\Theta)$ associated to the Lie-Leibniz triple $(\mathfrak{g},V,\theta)$. The two form $\alpha$ can be seen as the higher gauge field appearing in Leibniz gauge theories.

If we want to consider the case that $d\omega+[\omega,\omega]$ is uniquely defined by the Leibniz algebraic structure of $V$ and does not depend on the choice of $\mathfrak{g}$ and $\theta$, we can assume that $\alpha$ takes values in $Sq(V)$ because it is always a subspace of $\mathrm{Ker}(\theta)$ for every embedding tensor $\theta:V\to \mathfrak{g}$. Therefore, we can see the above formula (\ref{mc}) as the Maurer-Cartan equation for $V$ if $\alpha\in \Omega^{2}(U_{X},Sq(V))$.

\begin{de.}

We call the equation (\ref{mc}) for $\omega\in\Omega^{1}(U_{X},V)$ and $\alpha\in \Omega^{2}(U_{X},\mathrm{Ker}(\theta))$ the Leibniz Maurer-Cartan equation for $(\mathfrak{g},V,\theta)$. We call the same equation (\ref{mc}) for $\omega\in\Omega^{1}(U_{X},V)$ and $\alpha\in \Omega^{2}(U_{X},Sq(V))$ the Leibniz Maurer-Cartan equation for $V$.

\end{de.}

\begin{ex.}

When $(\mathfrak{g},V,\theta)=(\mathfrak{g},\mathfrak{g},Id_{\mathfrak{g}})$, $\mathrm{Ker}(\theta)=\{0\}$, $\alpha=0$ and the Leibniz Maurer-Cartan equation reduces to the usual Maurer-Cartan equation. 

\end{ex.}

\begin{ex.}

For every Leibniz algebra $V$, $(V/Sq(V),V,q)$ becomes a strict Lie-Leibniz triple where $q:V\to V/Sq(V)$ is the quotient map. The Maurer-Cartan equation for this Lie-Leibniz triple coincides with the Leibniz Maurer-Cartan equation for $V$. 

The Leibniz gauge theory associated to this type of a Lie-Leibniz triple was investigated in \cite{strobl2019leibniz}. In this article, the theory is called a Leibniz-Yang-Mills theory.

\end{ex.}

\begin{ex.}

We consider the Maurer-Cartan equation associated to an enhanced Leibniz algebra introduced in \cite{PhysRevD.94.021702,strobl2020enhanced}.

An enhanced Leibniz algebra is a triple $(t:W\to V,[-,-],\bullet)$ where $(V,[-,-])$ is a Leibniz algebra and a bilinear bracket $\bullet:V\times V\to W$ such that the following conditions are satisfied for all $u,v\in V$ and $w\in W$: 
\begin{itemize}
    \item $[t(w),v]=0,$
    \item $t(w)\bullet t(w)=0,$
    \item $u\bullet^{s}[v,v]=v\bullet^{s}[u,v],$
    \item $[v,v]=t(v\bullet v).$
\end{itemize}
Here $u\bullet^{s} v=\frac12(u\bullet v+v\bullet u)$ is the symmetrization of the $\bullet$-product.

When $\bullet^{s}=\bullet$, we call the triple $(t:W\to V,[-,-],\bullet)$ a symmetric enhanced Leibniz algebra.

For an enhanced Leibniz algebra $(t:W\to V,[-,-],\bullet)$, $\mathfrak{g}:=V/t(W)$ becomes a Lie algebra and $(V,\mathfrak{g},\theta)$ becomes a Lie-Leibniz triple where $\theta$ is the quotient map. Thus we can give the associated local rack structure $U_{X}$. We consider the Maurer-Cartan equation for a Maurer-Cartan form $\omega\in \Omega^{1}(U_{X},V)$. In this case, $\mathrm{Ker}(\theta)=\mathrm{Im}(t)$ and there is a 2-form $\alpha\in\Omega^{2}(U_{X},W)$ such that the Leibniz Maurer-Cartan equation can be expressed as
\begin{equation}
d\omega+[\omega,\omega]-t(\alpha)=0.
\end{equation}

\end{ex.}

\begin{ex.}

As a special case for the above example, we consider a differential crossed module $(\mathfrak{g},\mathfrak{h},\theta)$. This is an enhanced Leibniz algebra and there is a 2-form $\alpha\in\Omega^{2}(X,\mathfrak{g})$ such that
\begin{equation}
d\omega+[\omega,\omega]-t(\alpha)=0.
\end{equation}
Note that this equation is the Leibniz Maurer-Cartan equation for the Lie-Leibniz triple but not the Leibniz Maurer-Cartan equation for the Leibniz algebra because as a Leibniz algebra $\mathfrak{h}$ is a Lie algebra and thus the Leibniz Maurer-Cartan equation becomes a usual Maurer-Cartan equation.

\end{ex.}

\begin{ex.}\label{dgla}

We consider the Leibniz Maurer-Cartan equation for dg Lie-algebra valued differential forms. Let $(V=\oplus_{i\in\mathbb{Z}_{\leq 0}}V^{i},[-,-],\partial^{\bullet}:V^{\bullet}\to V^{\bullet+1})$ be a nonpositively differential graded Lie algebra. Then $(V^{0},V^{-1},\partial:V^{-1}\to V^{0})$ becomes a strict Lie-Leibniz triple and hence $V^{-1}$ becomes a Leibniz algebra via
\begin{equation}
[u,v]_{Leib}:=[\partial u,v].
\end{equation}
We give the associated local rack $U_{X}$. The Maurer-Cartan equation for $u\in\Omega^{1}(U_{X},V^{-1})$ and $w\in\Omega^{2}(U_{X},\mathrm{Ker}(\partial^{-1}))$ associated to the Lie-Leibniz triple $(V^{0},V^{-1},\partial:V^{-1}\to V^{0})$ is of the form
\begin{equation}
du+[\partial u,u]=w.
\end{equation}

If $w\in\Omega^{2}(M,\mathrm{Im}(\partial^{-2}))$, there is an element $w'\in\Omega^{2}(M,V^{-2})$ such that we can write
\begin{equation}
du+[\partial u,u]=\partial w'.
\end{equation}

When we want to consider the full structure of a general tensor hierarchy, we have to take such a dgLa.

\end{ex.}

\begin{re.}

Here we remark about the $\mathfrak{g}$-action. We take a Maurer-Cartan form $\omega$ of a Lie-Leibniz triple $(\mathfrak{g},V,\theta)$. Consider the $\mathfrak{g}$-action for the formula $d\omega+[\omega,\omega]\in\mathrm{Ker}(\theta)$.

When $(\mathfrak{g},V,\theta)$ is strict, 
\begin{equation}
\theta (a\cdot x)=[a,\theta(x)]=0
\end{equation}
for $a\in\mathfrak{g}$ and $x\in\mathrm{Ker}(\theta)$ and hence $\mathrm{Ker}(\theta)$ is $\mathfrak{g}$-invariant. Therefore, the $\mathfrak{g}$-action preserves the formula $d\omega+[\omega,\omega]\in\Omega^{2}(M,\mathrm{Ker}(\theta))$.

When $(\mathfrak{g},V,\theta)$ is not strict, the $\mathfrak{g}$-action does not always preserve the formula $d\omega+[\omega,\omega]\in\mathrm{Ker}(\theta)$.

\end{re.}

Next, we consider Leibniz algebra valued connections on a general smooth manifold $M$.

We introduce the logarithmic derivative $\delta(f)\in\Omega^{1}(M,V)$ of a Lie rack valued smooth function $f:M\to X$. Let $\omega_{X}$ be a Maurer-Cartan form associated to the Lie group-rack triple $(G,X,\Theta)$ whose tangent Lie-Leibniz triple is $(\mathfrak{g},V,\theta)$.

\begin{de.}

For a smooth function $f:M\to X$ with values in $X$, we call the $V$-valued 1-form
\begin{equation}
\omega^{f}_{M}:=f^{*}\omega_{X}:TM\to V
\end{equation}
in $\Omega^{1}(M,V)$ its logarithmic derivative.

\end{de.}

For $\omega^{f}_{M}$, $\theta\circ\omega^{f}_{M}(-):TM\to \mathrm{Im}(\theta)\subset\mathfrak{g}$ becomes the usual logarithmic derivative for $\Theta\circ f:M\to G'$.

We consider the Maurer-Cartan equation.

\begin{le.}

$\omega^{f}_{M}$ satisfies the Maurer-Cartan equation
\begin{equation}
d\omega^{f}_{M}+[\omega^{f}_{M},\omega^{f}_{M}]=\alpha^{f}_{M},
\end{equation}
where $\alpha^{f}_{M}\in\Omega^{1}(M,\mathrm{Ker}(\theta))$ is defined as
\begin{equation}
\omega^{f}_{M}:=f^{*}\alpha_{X}:TM\to \mathrm{Ker}(\theta).
\end{equation}

\end{le.}

\begin{proof}

We compute as follows.

\begin{align*}
d\omega^{f}_{M}&=f^{*}d\omega_{X}=f^{*}(-[\omega_{X},\omega_{X}]+\alpha_{X})\\
&=-[f^{*}\omega_{X},f^{*}\omega_{X}]+f^{*}\alpha_{X}=-[\omega^{f}_{M},\omega^{f}_{M}]+\alpha^{f}_{M}.    
\end{align*}
    
\end{proof}

From this proposition, we can define the curvature as the Maurer-Cartan defect. 

\begin{de.}

A flat connection for a Lie-Leibniz triple $(\mathfrak{g},V,\theta)$ on $M$ is a pair $(\omega_{M},\alpha_{M})$ where $\omega_{M}\in\Omega^{1}(M,V)$ and $\alpha_{M}\in\Omega^{2}(M,\mathrm{Ker}(\theta))$ which satisfies the Maurer-Cartan equation. The curvature of $(\omega_{M},\alpha_{M})$ is defined as $d\omega_{M}+[\omega_{M},\omega_{M}]-\alpha_{M}$.

\end{de.}

This definition of the curvature is consistent with the definitions given in articles in physics.

\section{Local gauge transformations on Leibniz-algebra valued forms}

In this section, we derive local gauge transformations on Leibniz algebra valued forms based on the theory of Lie-Leibniz triples and Lie group-rack triples.

Let $(\mathfrak{g},V,\theta)$ be a Lie-Leibniz triple, $(G,X,\Theta)$ be its integrated Lie group-rack triple whose local structure is $U_{X}$ and $\omega_{M}\in\Omega^{1}(M,V)$ be a Leibniz algebra valued one form. We want to construct the local (finite) gauge transformations parametrized by $C^{\infty}(M,U_{X})$. 

\begin{de.}\label{localgauge}

We define a local Leibniz gauge transformation on $\omega_{M}\in\Omega^{1}(M,V)$ parametrized by $x=x(m)=(x_{0}(m),\exp(\theta(x_{0}(m))))\in C^{\infty}(M,U_{X})$ as
\begin{equation}\label{leibgauge}
\delta_{x}\omega_{M}=Ad_{x^{-1}}\omega_{M}+x^{*}\omega_{X}    
\end{equation}

where $x^{-1}(m)=(-x_{0}(m),\exp(-\theta(x_{0}(m))))$ and $Ad_{x^{-1}}\omega_{M}$ is the pointwise rack action of $x^{-1}(m)$ on $\omega_{M,x}$ induced by the differential of the rack product and $\omega_{X}$ is the local Maurer-Cartan form of $X$.

\end{de.}

Note that the group action of $\Theta(x)\in G$ on $\omega_{M}$ coincides with the rack action of $x\in X$ and we can write as
\begin{align*}
\delta_{x}\omega_{M}:&=Ad_{x^{-1}}\omega_{M}+x^{*}\omega_{X}\\
& =\Theta(x)^{-1}\cdot\omega_{M}+x^{*}\omega_{X}  
\end{align*}

We show that this has the desirable properties as a gauge transformation on a Leibniz algebra valued one form. 

First, we check the compatibility of the usual gauge transformation of $\Theta(x)\in G$ on $\theta\circ\omega_{M}\in\Omega(M,\mathfrak{g})$.

We prepare the following lemma.

\begin{le.}\label{lemma1}

Let $(\mathfrak{g},V,\theta)$ be a Lie-Leibniz triple and $(G,X,\Theta)$ be its integrated Lie group-rack triple. For $v\in V$ and $x\in X$, we have
\begin{equation}\label{lemma}
\theta(\Theta(x)\cdot v)=Ad_{\Theta(x)}\theta(v).    
\end{equation}

\end{le.}

\begin{proof}

Let $t\mapsto v(t)\in X$ be a smooth curve on $t\in[-1,1]$ satisfying $v(0)=e$ and $dv/dt(0)=v\in V$. Then $t\mapsto \Theta(v(t))\in G$ is a smooth curve on $t\in[-1,1]$ satisfying $\Theta(v(0))=e_{G}$ and 
\[
\left.\frac{d\Theta(v(t))}{dt}\right|_{t=0}=\theta(v).
\]

Due to the quadratic constraint, we have
\begin{equation}
\Theta(\Theta(x)\cdot v(t))=\Theta(x)\Theta(v(t))\Theta(x)^{-1}.    
\end{equation}

Differentiating this formula at $t=0$, we have (\ref{lemma}).
    
\end{proof}

Using this lemma, we can derive the relation between local Leibniz gauge transformations and usual gauge transformations.

\begin{pr.}

In the setting of Definition \ref{localgauge}, we have
\begin{equation}
\theta(\delta_{x}\omega_{M})=Ad_{\Theta(x)^{-1}}\theta(\omega_{M})+\Theta(x)^{*}\omega_{G'}
\end{equation}
where $\omega_{\mathrm{Im}(\Theta)}$ is the Maurer-Cartan form on $G'$.

\end{pr.}

\begin{proof}
We compute as follows.
\begin{align*}
 \theta(\delta_{x}\omega_{M})&=\theta (\Theta(x)\cdot\omega_{M})+\theta(x^{*}\omega_{X})\\
 &=Ad_{\Theta(x)}\theta(\omega_{M})+\Theta(x)^{*}\omega_{\mathrm{Im}(\Theta)}.   
\end{align*}
Here we used the Lemma \ref{lemma1} for the second equation.

\end{proof}

In particular, when $(\mathfrak{g},V,\theta)=(\mathfrak{g},\mathfrak{g},id)$, the transformation (\ref{leibgauge}) coincides with the usual gauge transformation.

Next, we derive the infinitesimal action for the gauge transformations.

\begin{pr.}

The infinitesimal gauge transformation parametrized by a $V$-valued function $v=v(m)\in C^{\infty}(M,V)$ is as follows. 
\begin{equation}
\delta_{v}\omega_{M}=-ad_{v}\omega_{M}+dv.
\end{equation}
where $ad_{v}=[v,-]$ is the Leibniz action and $dv\in\Omega^{1}(M,V)$ is the differential of $v$.

\end{pr.}

\begin{proof}
Let $t\mapsto v(t)\in C^{\infty}(M,U_{X})$ be a one-parameter family of functions where $t\in[-1,1]$, such that $v(0)=e$ is the constant map and that $dv/dt(0)=v\in C^{\infty}(M,V)$. We want to derive the formula of 
\begin{equation}
\delta_{v}\omega_{M}:=\left.\frac{d}{dt}\delta_{v(t)}\omega_{M}\right|_{t=0}.
\end{equation}

We compute
\begin{align*}
\delta_{v}\omega_{M}&=\left.\frac{d}{dt}\delta_{v(t)}\omega_{M}\right|_{t=0}\\
&=\left.\frac{d}{dt}(\Theta(v(t))^{-1}\cdot\omega_{M}+v(t)^{*}\omega_{X})\right|_{t=0}\\  
&=-\theta(v)\cdot\omega_{M}+\omega_{X,e}\\
&=-ad_{v}\omega_{M}+dv.
\end{align*}

\end{proof}

On a Leibniz algebra valued one form, there is another gauge transformation parametrized by $\omega_{u}\in\Omega^{1}(M,U_{X}\cap\mathrm{Ker}(\Theta))$.

Note that an element of $U_{X}\cap\mathrm{Ker}(\Theta)$ can be written as $(u,e_{G})\in U_{X}\cap\mathrm{Ker}(\Theta)$ where $u$ is an element of $\mathrm{Ker}(\theta)$. 

\begin{de.}

We define a gauge transformation on $\omega_{M}\in\Omega^{1}(M,V)$ parametrized by $\omega_{u}\in \Omega^1(M,\mathrm{Ker}(\Theta))$ as
\begin{equation}\label{leibgauge2}
\delta_{\omega_{u}}\omega_{M}:=\omega_{M}+\omega_{u}.
\end{equation}

\end{de.}

Locally, $\mathrm{Ker}(\Theta)$ is isomorphic to $\mathrm{Ker}(\theta)$ and hence its infinitesimal gauge transformation parametrized by $\omega'_{u}\in \Omega^1(M,\mathrm{Ker}(\theta))$ can be written as
\begin{equation}
\delta_{\omega'_{u}}\omega_{M}:=\omega_{M}+\omega'_{u}.
\end{equation}

If we combine these two gauge transformations, we obtain the following result about their infinitesimal gauge transformations.

\begin{th.}

The infinitesimal gauge transformation associated to two local gauge transformations (\ref{leibgauge}) and (\ref{leibgauge2}) parametrized by $v=v(m)\in C^{\infty}(M,V)$ and $\omega'_{u}\in \Omega^1(M,\mathrm{Ker}(\theta))$ becomes
\begin{equation}
\delta\omega_{M}=-ad_{v}\omega_{M}+dv+\omega_{u'}.    
\end{equation}

\end{th.}

This infinitesimal gauge transformation coincides with the Leibniz gauge transformations introduced in articles in physics. Thus our local Leibniz gauge transformation can be seen as locally integrated object of the infinitesimal gauge transformation in Leibniz gauge theories.

\section{Local parallel transports associated to Leibniz algebra 1-forms}

In this section, we construct a Leibniz analog of a parallel transport associated to a Leibniz algebra valued one form. An ordinary parallel transport associated to a Lie algebra valued one form can be expressed as a smooth functor from the path groupoid to the delooping groupoid \cite{schreiber2007parallel}. When we consider the Lie rack analog of this expression, a Leibniz parallel transport would be a smooth prefunctor from the path rackoid to the delooping rackoid. 

First, we summarize about the basics of rackoids, the "oidification" of racks introduced as integrated objects of Leibniz algebroids\cite{laurent2016lie}. Note that the idea to use rackoids to analyze the geometric structures in physics has already appeared in \cite{ikeda2021global}.

A rackoid does not have the structure of a category but has the structure of a precategory.

\begin{de.}

A precategory is a pair of sets $(\Gamma,M)$ with surjective maps $s,t:\Gamma\rightarrow M$ and a map $\epsilon:M\rightarrow\Gamma$ such that $s\circ\epsilon=t\circ\epsilon=id_{M}$.

\end{de.}

In short, a precategory is a category without the composition of morphisms.

The following example is the Leibniz and local rack analog of the category of Lie algebra valued one forms. 

\begin{ex.}

Let $(G,X,\Theta)$ be a Lie group-rack triple with the local rack structure $U_{X}$ whose tangent Lie-Leibniz triple is $(\mathfrak{g},V,\theta)$. We can consider the precategory of Leibniz algebra valued 1-forms on a manifold $M$ and their local gauge transformations $(LeibGauge_{loc},\Omega^{1}(M,V))$, where $LeibGauge_{loc}$ consists of $h_{A,A'}\in C^{\infty}(M,U_{X})$ such that the associated gauge transformation maps $A$ to $A'$, with $s(h_{A,A'})=A$, $t(h_{A,A'})=A'$ and $\epsilon(A)=\epsilon_{A,A}$ the constant map at $(0,e_{G})\in U_{X}$, whose associated gauge transformation is the identity map.

\end{ex.}

We define a prefunctor between two precategories.

\begin{de.}

Let $(\Gamma_{1},M_{1})$ and $(\Gamma_{2},M_{2})$ be precategories. A prefunctor $F:(\Gamma_{1},M_{1})\to(\Gamma_{2},M_{2})$ is a pair of maps $(F_{\Gamma}:\Gamma_{1}\to\Gamma_{2},F_{M}:M_{1}\to M_{2})$ such that $s(F_{\Gamma}(\gamma_{1}))=F_{M}(s(\gamma_{1}))$ and $t(F_{\Gamma}(\gamma_{1}))=F_{M}(t(\gamma_{1}))$ holds for all $\gamma_{1}\in\Gamma_{1}$ and $\epsilon\circ F_{M}=F_{\Gamma}\circ F_{M}$.
\end{de.}

A rackoid is a precategory with additional conditions.
 
 \begin{de.}

A bisection $Bis(\Gamma)$ of a precategory $(\Gamma,M,s,t,\epsilon)$ is a map $\sigma:M\rightarrow\Gamma$ which is right inverse to $s$ and for which $t\circ\sigma$ is a bijection. This is equivalent to a subset $\Sigma\subset\Gamma$ such that $s,t:\Sigma\rightarrow M$ are bijective.

A rackoid is a precategory $(\Gamma,M,s,t,\epsilon)$ with a composition law $\triangleright:(\Sigma,\gamma)\mapsto\Sigma\triangleright\gamma\in\Gamma$ that maps a bisection $\Sigma\in Bis(\Gamma)$ and an element $\gamma\in\Gamma$ to $\Sigma\triangleright\gamma\in\Gamma$ such that $\Sigma\triangleright-:\Gamma\rightarrow\Gamma$ is a bijection and such that

\begin{equation}\label{bis1}
\Sigma\triangleright(T\triangleright\gamma)=(\Sigma\triangleright T)\triangleright(\Sigma\triangleright\gamma),
\end{equation}
\begin{equation}\label{bis2}
s(\Sigma\triangleright\gamma)=t\circ\sigma(s(\gamma)),\ t(\Sigma\triangleright\gamma)=t\circ\sigma(t(\gamma))
\end{equation}
holds for all $\Sigma,T\in Bis(\Gamma), \gamma\in\Gamma$. 

\end{de.}

Note that $(Bis(\Gamma),\triangleright)$ is a rack, a set with a binary operation $\triangleright$. 

A Lie rackoid is a rackoid in the smooth setting. 
 
 \begin{de.}

A smooth precategory is a pair of smooth manifolds $(\Gamma,M)$, where $M$ is a compact manifold while $\Gamma$ is allowed to be infinite-dimensional, with submersions $s,t:\Gamma\rightarrow M$ and a smooth map $\epsilon:M\rightarrow\Gamma$ such that $s\circ\epsilon=t\circ\epsilon=id_{M}$.

A smooth bisection $Bis(\Gamma)$ of a smooth precategory $(\Gamma,M,s,t,\epsilon)$ is a smooth map $\sigma:M\rightarrow\Gamma$ that is the right inverse of $s$ for which $t\circ\sigma$ is a diffeomorphism. This is equivalent to a subset $\Sigma\subset\Gamma$ such that $s,t:\Sigma\rightarrow M$ are diffeomorphic.

A Lie rackoid is a smooth precategory $(\Gamma,M,s,t,\epsilon)$ with a smooth composition law $\triangleright:(\Sigma,\gamma)\mapsto\Sigma\triangleright\gamma\in\Gamma$ for all bisections $\Sigma\in Bis(\Gamma)$ and $\gamma\in\Gamma$ such that $\Sigma\triangleright-:\Gamma\rightarrow\Gamma$ is a diffeomorphism and such that (\ref{bis1}) and (\ref{bis2}) holds for all $\Sigma,T\in Bis(\Gamma), \gamma\in\Gamma$. 
\end{de.}

Note that $(Bis(\Gamma),\triangleright)$ is a rack, a set with a binary operation $\triangleright$.  

For the discussion in this section, there are two important Lie rackoids: a path rackoid and a delooping rackoid. The former was introduced in \cite{laurent2020lie} and the latter is a special case of a bundle of a Lie racks introduced in \cite{laurent2016lie}. 

\begin{ex.}

Let $Path(M)$ be the space of smooth paths on $M$ $\gamma:[0,1]\rightarrow M$. Then $(Path(M),M)$ becomes a smooth precategory with $s(\gamma)=\gamma(0),t(\gamma)=\gamma(1)$, and unit map being a constant map.

\begin{equation}
Bis(Path(M))=\{\gamma:[0,1]\rightarrow C^{\infty}(M,M)|\gamma_{0}=id_{M}\ and\ \gamma_{1}\ diffeomorphism\}.
\end{equation}

A rack product for two bisections $\phi$ and $\psi$ by
\begin{equation}
(\psi\triangleright\phi)=\psi^{-1}_{1}\phi_{t}\psi_{1}.
\end{equation}

A rack action for a bisection $\phi$ and $\gamma\in X$ by
\begin{equation}
(\psi\triangleright\gamma)(t)=(t\mapsto\psi^{-1}_{1}(\gamma(t))).
\end{equation}

\end{ex.}

\begin{ex.}

We can see a pointed rack as a one-object rackoid. Let $(X,\triangleright,e)$ be a pointed rack. Then we can consider the precategory $(X,*)$ where $*$ is a point, whose source and target map is $s,t:X\to *$ and whose unit map is $\epsilon:*\mapsto e$. The bisection consists of the elements of $X$ and the rack product and the rack action are defined via the rack product on $X$. Thus this precategory becomes a rackoid. If $(X,\triangleright,e)$ is a Lie rack, this rackoid becomes a Lie rackoid.

\end{ex.}

We introduce the local version of these structures.

\begin{de.}

A local rackoid is a precategory $(\Gamma,M,s,t,\epsilon)$ with a subset $(Bis(\Gamma)\times\Gamma)_{loc}\subset Bis(\Gamma)\times\Gamma$ and a composition law $\triangleright:(\Sigma,\gamma)\mapsto\Sigma\triangleright\gamma\in\Gamma$ that maps a local bisection $(\Sigma,\gamma)\in (Bis(\Gamma)\times\Gamma)_{loc}$ to $\Sigma\triangleright\gamma\in\Gamma$ which satisfies the following conditions:
\begin{enumerate}
    \item The equations (\ref{bis1}) and (\ref{bis2}) holds for all $\Sigma,T\in Bis(\Gamma), \gamma\in\Gamma$ such that the composition law exists.
    \item If $\Sigma\triangleright x=\Sigma\triangleright y$ then $x=y$.
\end{enumerate}
 Note that $(Bis(\Gamma),\triangleright)$ is a local rack with a subset $(Bis(\Gamma)\times Bis(\Gamma))_{loc}\subset Bis(\Gamma)\times Bis(\Gamma)$ defined by
\begin{equation}
(Bis(\Gamma)\times Bis(\Gamma))_{loc}:=\{(\Sigma,T)\in Bis(\Gamma)\times Bis(\Gamma)|\forall m\in M,\ (\Sigma, T(m))\in(Bis(\Gamma)\times\Gamma)_{loc}\}    
\end{equation}
and a binary operation $\triangleright:(Bis(\Gamma)\times Bis(\Gamma))_{loc}\to Bis(\Gamma)$ derived from the local rack action.

\end{de.}

The following example shows that the local structure of a Lie rackoid can be expressed as a local Lie rackoid.

\begin{ex.}

Let $(\Gamma,M,s,t,\epsilon)$ be a Lie rackoid with a composition law $\triangleright:(\Sigma,\gamma)\mapsto\Sigma\triangleright\gamma\in\Gamma$. Take a submanifold $\Gamma'\subset \Gamma$ such that the restriction of $s,t$ to $\Gamma'$ is surjective and $\epsilon(M)\subset\Gamma'$. Then $(\Gamma',M,s,t,\epsilon)$ becomes a local Lie rackoid with the composition law induced by the original Lie rackoid, where 
\begin{equation}
(Bis(\Gamma')\times\Gamma')_{loc}=\{(\Sigma,\gamma)\in Bis(\Gamma')\times \Gamma'|\Sigma\triangleright \gamma\in\Gamma'\}.    
\end{equation}

We call $(\Gamma',M,s,t,\epsilon)$ a local Lie subrackoid of $(\Gamma,M,s,t,\epsilon)$.
    
\end{ex.}

If we focus on the local structures of a path rackoid and a delooping rackoid, we obtain the associated local Lie subrackoids. We use these local Lie subrackoids later.

Let $\omega^{V}_{M}\in \Omega^{1}(M,V)$ be a Leibniz algebra valued one form on $M$. Then $\theta\circ\omega^{V}_{M}\in \Omega^{1}(M,\mathfrak{g})$ is a Lie algebra valued one form and defines the parallel transport via
\begin{equation}
P(M)\ni\gamma\mapsto P\exp\left(\int^{1}_{0}\theta\circ\omega^{V}_{M,\gamma(t)}\left(\frac{d\gamma(t')}{dt'}\middle|_{t'=t}\right) dt\right).
\end{equation} 
We want to construct the local parallel transport associated to $\omega^{V}_{M}$. We denote it by $P\exp(\omega^{V}_{M})$. 

To construct the local parallel transport, we use the theory of Magnus expansions. First, we summarize Magnus expansions associated to Lie group valued differential equations. We refer to \cite{blanes2009magnus,iserles2008magnus} for basics of this topic.

Mathematically, the path ordered exponential is the $G$-valued function $y(t)$ which satisfies the differential equation
\begin{equation}
\frac{dy}{dt}=A(t)y,\ y(0)=e_{G}
\end{equation}
where $A(t)$ is a $\mathfrak{g}$-valued function. Magnus theorem states that, under some conditions of convergence, this solution can be expressed as the exponential
\begin{equation}
y(t)=\exp(\Omega(t))
\end{equation}
where $\Omega(t)$ is a $\mathfrak{g}$-valued function defined as the solution of the following differential equation.

\begin{equation}
\frac{d\Omega}{dt}=d\exp^{-1}(A(t)),\ \Omega(0)=0,
\end{equation}
\begin{equation}
d\exp^{-1}(A)=\sum^{\infty}_{k=0}\frac{B_{k}}{k!}ad^{k}_{\Omega}(A)
\end{equation}
where $B_{k}$ is the $k$-th Bernoulli number and $ad^{k}_{\Omega}(A)$ is defined by the formula
\begin{equation}
ad^{0}_{\Omega}(A)=A,\ ad_{\Omega}(A)=[\Omega,A],\ ad^{j}_{\Omega}(A)=[\Omega,ad^{j-1}_{\Omega}(A)].
\end{equation}
This equation leads to an infinite series for $\Omega(t)$, which is called a Magnus expansion. The fist terms of this expansion are as follows.
\begin{align*}
\Omega(t)&=\int^{t}_{0}A(t_{1})dt_{1}-\frac12\int^{t}_{0}\int^{t_{1}}_{0}[A(t_{2}),A(t_{1})]dt_{2}dt_{1}\\
&+\frac14 \int^{t}_{0}\int^{t_{1}}_{0}\int^{t_{2}}_{0}[A(t_{3}),[A(t_{2}),A(t_{1})]]dt_{3}dt_{2}dt_{1}\\
&+\frac{1}{12} \int^{t}_{0}\int^{t_{1}}_{0}\int^{t_{2}}_{0}[[A(t_{3}),A(t_{2})],A(t_{1})]dt_{3}dt_{2}dt_{1}+\cdots
\end{align*}
An important feature of the expansion is that it is a linear combination of Lie brackets and integrals and thus $\Omega(t)\in\mathfrak{g}$. We write $C_{conv}^{\infty}([0,1],\mathfrak{g})\subset C^{\infty}([0,1],\mathfrak{g})$ for the subset of $\mathfrak{g}$ valued functions whose Magnus expansion converges.

Locally, the parallel transport associated to a Lie algebra valued form can be expressed in terms of Magnus expansions. For $\omega^{\mathfrak{g}}_{M}\in\Omega^{1}(M,\mathfrak{g})$ and the path $\gamma:[0,1]\to M$ with a sitting instant, we define
\begin{equation}
A^{\mathfrak{g}}_{M,\gamma}(t):=\omega^{\mathfrak{g}}_{M,\gamma(t)}\left(\frac{d\gamma(t')}{dt'}\middle|_{t'=t}\right)\in C^{\infty}([0,1],\mathfrak{g}).    
\end{equation}
Then its path ordered exponential defines the parallel transport functor and, if $A^{\mathfrak{g}}_{M,\gamma}(t)\in C_{conv}^{\infty}([0,1],\mathfrak{g})$, this functor can be expressed in terms of Magnus expansions:
\begin{equation}
P(M)\ni\gamma\mapsto P\exp\left(\int^{1}_{0}A^{\mathfrak{g}}_{M,\gamma}(t)dt\right)=\exp(\Omega(1)),    
\end{equation}
\begin{align*}
\Omega(t)&=\int^{t}_{0}A^{\mathfrak{g}}_{M,\gamma}(t_{1})dt_{1}-\frac12\int^{t}_{0}\int^{t_{1}}_{0}[A^{\mathfrak{g}}_{M,\gamma}(t_{2}),A^{\mathfrak{g}}_{M,\gamma}(t_{1})]dt_{2}dt_{1}\\
&+\frac14 \int^{t}_{0}\int^{t_{1}}_{0}\int^{t_{2}}_{0}[A^{\mathfrak{g}}_{M,\gamma}(t_{3}),[A^{\mathfrak{g}}_{M,\gamma}(t_{2}),A^{\mathfrak{g}}_{M,\gamma}(t_{1})]]dt_{3}dt_{2}dt_{1}\\
&+\frac{1}{12} \int^{t}_{0}\int^{t_{1}}_{0}\int^{t_{2}}_{0}[[A^{\mathfrak{g}}_{M,\gamma}(t_{3}),A^{\mathfrak{g}}_{M,\gamma}(t_{2})],A^{\mathfrak{g}}_{M,\gamma}(t_{1})]dt_{3}dt_{2}dt_{1}+\cdots.
\end{align*}

Now we consider how to construct the local parallel transport associated to Leibniz algebra valued one form $\omega^{V}_{M}\in\Omega^{1}(M,V)$. 

First we need to construct the local path ordered exponential associated to a path in a Leibniz algebra.

\begin{pr.}

Let $(G,X,\Theta)$ be a Lie group-rack triple with the local rack structure $U_{X}$ whose tangent Lie-Leibniz triple is $(\mathfrak{g},V,\theta)$, $I:=[0,1]$ and $A\in C^{\infty}(I,V)$ be a smooth curve in its Leibniz algebra. We define the evolution map as follows.
\begin{equation}
evol_{V}:C^{\infty}(I,V)\to U_{X},\ A\mapsto\left(\Omega(1),P\exp\int^{1}_{0}\theta(A(t))dt\right)
\end{equation}
where $\Omega(t)$ is defined as the solution of the following differential equation
\begin{equation}
\frac{d\Omega}{dt}=d\exp^{-1}(A(t)),\ \Omega(0)=0,
\end{equation}
\begin{equation}
d\exp^{-1}(A)=\sum^{\infty}_{k=0}\frac{B_{k}}{k!}ad^{k}_{-,\Omega}(A)
\end{equation}
where $ad^{k}_{-,\Omega}(A)$ is defined by the formula
\begin{equation}
ad^{0}_{-,\Omega}(A)=A,\ ad_{\Omega}(A)=[\Omega,A]_{-},\ ad^{j}_{\Omega}(A)=[\Omega,ad^{j-1}_{\Omega}(A)]_{-}.
\end{equation}
and $P\exp\int^{1}_{0}\theta(A(t))dt$ is the usual path ordered exponential associated to $\theta(A(-))\in C^{\infty}(I,\mathfrak{g})$. Then there is a subset $C^{\infty}_{conv}(I,V)\subset C^{\infty}(I,V)$ such that $evol_{V}$ defines a well-defined map $evol_{V}:C_{conv}^{\infty}(M,V)\to U_{X}$. 

\end{pr.}

\begin{proof}

In terms of the Magnus expansion, the expansion of $\Omega(t)$ becomes
\begin{align*}
\Omega(t)&=\int^{t}_{0}A(t_{1})dt_{1}-\frac12\int^{t}_{0}\int^{t_{1}}_{0}[A(t_{2}),A(t_{1})]_{-}dt_{2}dt_{1}\\
&+\frac14 \int^{t}_{0}\int^{t_{1}}_{0}\int^{t_{2}}_{0}[A_{3}(t_{3}),[A(t_{2}),A(t_{1})]_{-}]_{-}dt_{3}dt_{2}dt_{1}\\
&+\frac{1}{12} \int^{t}_{0}\int^{t_{1}}_{0}\int^{t_{2}}_{0}[[A_{3}(t_{3}),A(t_{2})]_{-},A(t_{1})]_{-}dt_{3}dt_{2}dt_{1}+\cdots.
\end{align*}
Note that we used not the original Leibniz bracket but the antisymmetrized bracket to make the formula $\Omega'(0)=A(0)$ hold. We define $C^{\infty}_{conv}(M,V)$ as the subspace of $C^{\infty}(M,V)$ such that, if $A\in C^{\infty}_{conv}(M,V)$, the associated expansion of $\Omega(1)$ converges and $(\Omega(1),\exp(\theta(\Omega(1))))\in U_{X}$. 

To check that $evol_{V}(A)$ is well-defined for all $A\in C_{conv}^{\infty}(I,V)$, we have to show that $(\Omega(1),P\exp\int^{1}_{0}\theta(A(t))dt)\in U_{X}$. Take $\Omega(1)$ as the Magnus expansion associated to the Leibniz bracket. Like as the Magnus expansion of a Lie algebra, this expansion is a linear combination of Leibniz brackets and integrals and thus $\Omega(t)\in V$.

We consider the Magnus expansion of $\tilde{\Omega}(t):=\theta\circ\Omega(t)\in \mathfrak{g}$. The associated differential equation becomes as follows.
\begin{equation}
\frac{d\tilde\Omega}{dt}=\theta \left(d\exp^{-1}(A(t))\right),\ \tilde\Omega(0)=0,
\end{equation}
\begin{align*}
\theta\left(d\exp^{-1}(\theta\circ A)\right)&=\sum^{\infty}_{k=0}\frac{B_{k}}{k!}\theta\circ (ad^{k}_{-,\Omega}(A))\\
&=\sum^{\infty}_{k=0}\frac{B_{k}}{k!}ad^{k}_{\tilde\Omega}(\theta(A)).
\end{align*}
Here the second equality is derived due to the quadratic constraint of the Lie-Leibniz triple. This differential equation means that $\exp(\tilde\Omega(t))$ satisfies the differential equation for the path ordered exponential and thus it coincides with $P\exp(\int^{1}_{0}\theta(A(t))dt)$. In terms of Magnus expansions, the expansion of $\tilde\Omega(t)$ becomes
\begin{align*}
\tilde\Omega(t)&=\int^{t}_{0}\theta(A(t_{1}))dt_{1}-\frac12\int^{t}_{0}\int^{t_{1}}_{0}\theta([A(t_{2}),A(t_{1})]_{-})dt_{2}dt_{1}\\
&+\frac14 \int^{t}_{0}\int^{t_{1}}_{0}\int^{t_{2}}_{0}\theta([A_{3}(t_{3}),[A(t_{2}),A(t_{1})]_{-}]_{-})dt_{3}dt_{2}dt_{1}\\
&+\frac{1}{12} \int^{t}_{0}\int^{t_{1}}_{0}\int^{t_{2}}_{0}\theta([[A_{3}(t_{3}),A(t_{2})]_{-},A(t_{1})]_{-})dt_{3}dt_{2}dt_{1}+\cdots\\
&=\int^{t}_{0}\theta(A(t_{1}))dt_{1}-\frac12\int^{t}_{0}\int^{t_{1}}_{0}[\theta(A(t_{2})),\theta(A(t_{1}))]_{\mathfrak{g}}dt_{2}dt_{1}\\
&+\frac14\int^{t}_{0}\int^{t_{1}}_{0}\int^{t_{2}}_{0}[\theta(A_{3}(t_{3})),[\theta(A(t_{2})),\theta(A(t_{1}))]_{\mathfrak{g}}]_{\mathfrak{g}}dt_{3}dt_{2}dt_{1}\\
&+\frac{1}{12} \int^{t}_{0}\int^{t_{1}}_{0}\int^{t_{2}}_{0}[[\theta(A_{3}(t_{3})),\theta(A(t_{2}))]_{\mathfrak{g}},\theta(A(t_{1}))]_{\mathfrak{g}}dt_{3}dt_{2}dt_{1}+\cdots
\end{align*}

and thus $\tilde\Omega(t)$ is the Magnus expansion associated to $P\exp(\int^{1}_{0}\theta(A(t)))dt$. Therefore, when the Magnus expansion converges, the map is well-defined.

\end{proof}

An ordinary parallel transport gives a functor from the path groupoid of the manifold to the delooping groupoid of the structure group. Comparing with the ordinary case, we want to see a Leibniz parallel transport as a smooth prefunctor between the path rackoid on $M$ and the structure rack viewed as a one-object Lie rackoid. Therefore, it is desirable to construct local parallel transport as a smooth prefunctor between the local path rackoid and the delooping local Lie rackoid.

We prepare a $V$-valued 1-form $\omega^{V}_{M}\in\Omega^{1}(M,V)$.

\begin{th.}

Every $V$-valued 1-form $\omega^{V}_{M}\in\Omega^{1}(M,V)$, defines a smooth prefunctor between the precategory of local Lie subrackoids of the path rackoid over $M$ and delooping rackoid of $X$.
 
\end{th.}

\begin{proof}

Let $\gamma:[0,1]\to M$ be a path in $M$. Then 
\begin{equation}
A^{V}_{M,\gamma}:t_{0}\mapsto \omega^{V}_{M,\gamma(t_{0})}\left(\frac{d\gamma(t)}{d t}\middle|_{t=t_{0}}\right)
\end{equation} 
gives an element of $C^{\infty}(I,V)$. We define a submanifold of the path rackoid $Path_{conv}(M)\subset Path(M)$ such that, if $\gamma\in Path_{conv}(M)$, then $A^{V}_{M,\gamma}\in C^{\infty}_{conv}(I,V)$. Then $(Path_{conv}(M),M)$ is a local Lie subrackoid of the path rackoid because $A^{V}_{M,\epsilon(m)}=0\in V$ for all $m\in M$. For $\gamma\in Path_{conv}(M)$, $evol_{V}(A^{V}_{M,\gamma})$ is an element of $U_{X}$. Therefore, the assignment given by
\begin{equation}\label{parallel}
Path_{conv}(M)\ni\gamma\mapsto evol_{V}(A^{V}_{M,\gamma})=\left(\Omega(1),P\exp\int^{1}_{0}\theta(A(t))dt\right)\in U_{X}    
\end{equation}
\begin{align*}
\Omega(t)&=\int^{t}_{0}A^{V}_{M,\gamma}(t_{1})dt_{1}-\frac12\int^{t}_{0}\int^{t_{1}}_{0}[A^{V}_{M,\gamma}(t_{2}),A^{V}_{M,\gamma}(t_{1})]_{-}dt_{2}dt_{1}\\
&+\frac14 \int^{t}_{0}\int^{t_{1}}_{0}\int^{t_{2}}_{0}[A^{V}_{M,\gamma}(t_{3}),[A^{V}_{M,\gamma}(t_{2}),A^{V}_{M,\gamma}(t_{1})]_{-}]_{-}dt_{3}dt_{2}dt_{1}\\
&+\frac{1}{12} \int^{t}_{0}\int^{t_{1}}_{0}\int^{t_{2}}_{0}[[A^{V}_{M,\gamma}(t_{3}),A^{V}_{M,\gamma}(t_{2})]_{-},A^{V}_{M,\gamma}(t_{1})]_{-}dt_{3}dt_{2}dt_{1}+\cdots.
\end{align*}
and
\begin{equation}
M\ni m\mapsto *=\{pt\}
\end{equation}
defines a smooth prefunctor from $(Path_{conv}(M),M)$ to $(U_{X},*)$.

\end{proof}

When $\gamma\in Path_{conv}(M)$ s a path in $M$ with a sitting instant, $\Theta(evol_{V}(A^{V}_{M,\gamma}))$ coincides with the usual parallel transport associated to $\theta\circ\omega^{V}_{M}\in\Omega^{1}(M,\mathfrak{g})$. Thus this Leibniz parallel transport can be seen as a generalization of the usual parallel transport.

\section{future directions}

In this paper, we focused on the local aspects of the geometric structures in Leibniz gauge theories. If we want to obtain the global structure, first we have to study the general structure of Lie group-rack triples. In the near future, we will start from the simple cases, such as enhanced Leibniz algebras.

The most fundamental problem for the geometry of Leibniz gauge theories is to find a geometric interpretation of the full of tensor hierarchies. In this paper, we did not consider about the curvature of the new two form gauge field and the necessity of three or higher forms. In the study of general tensor hierarchies, not only one and two forms but also higher forms are needed to maintain the gauge covariance of the field strength. Incorporating those studies into the geometric structures introduced in this paper is an important task. To do this, a higher notion of a Lie rackoid would be needed. 

Some higher geometric structures are studied well. In particular, gauge theories of principal 2-bundles are most understood higher gauge theories\cite{schreiber2011smooth}. A crossed module is an instance of augmented Leibniz algebras, therefore we can expect that there is a Leibniz gauge theoretic approach to the gauge theory of principal 2-bundles.

There are some other approaches for geometric aspects of higher gauge theories, such as higher groupoids or dg manifolds. It would be interesting to study the relation between these approaches and the approach in this paper. 

\bigskip

\

$\,$

$\,$

\bibliography{myref}
\bibliographystyle{unsrt}

\end{document}